\documentclass[%
 reprint,superscriptaddress,
 amsmath,amssymb,prb,longbibliography,
]{revtex4-2}

\usepackage{enumerate}
\usepackage{graphicx}
\usepackage{dcolumn}
\usepackage{bm}
\usepackage{color}
\usepackage{siunitx}
\usepackage{tabularx}
\usepackage{booktabs}
\usepackage[normalem]{ulem} 
\usepackage{xcolor}
\usepackage{comment}

\makeatletter
\AtBeginDocument{\setcitestyle{super,open={},close={}}\NAT@set@cites}
\makeatother

\def \CTS{Co$_{1/3}$TaS$_{2}$}

\def \TNo{$T_{\mathrm N1}$}
\def \TNt{$T_{\mathrm N2}$}

\def \Tb{$T<T_{\mathrm{N2}}$}
\def \Ti{$T_{\mathrm{N2}}<T<T_{\mathrm{N1}}$}

\begin{document}

\title{Persistent field tunability of three-state nematicity driven by triple-Q spin textures}

\author{Pyeongjae Park}
\affiliation{Materials Science \& Technology Division, Oak Ridge National Laboratory, Oak Ridge, TN 37831, USA}
\affiliation{Department of Physics and Astronomy, Seoul National University, Seoul 08826, Republic of Korea}
\affiliation{Center for Quantum Materials, Seoul National University, Seoul 08826, Republic of Korea}

\author{Woonghee Cho}
\affiliation{Department of Physics and Astronomy, Seoul National University, Seoul 08826, Republic of Korea}
\affiliation{Center for Quantum Materials, Seoul National University, Seoul 08826, Republic of Korea}

\author{Romain Sibille}
\affiliation{PSI Center for Neutron and Muon Sciences, 5232, Villigen PSI, Switzerland}

\author{Si Athena Chen}
\affiliation{Neutron Scattering Division, Oak Ridge National Laboratory, Oak Ridge, TN 37831, USA}

\author{Matthias D. Frontzek}
\affiliation{Neutron Scattering Division, Oak Ridge National Laboratory, Oak Ridge, TN 37831, USA}

\author{Je-Geun Park}
\affiliation{Department of Physics and Astronomy, Seoul National University, Seoul 08826, Republic of Korea}
\affiliation{Center for Quantum Materials, Seoul National University, Seoul 08826, Republic of Korea}
\affiliation{Institute of Applied Physics, Seoul National University, Seoul 08826, Republic of Korea}
\affiliation{KOMQUEST Center, Seoul National University, 08826, Korea}

\author{Cristian D. Batista}
\affiliation{Department of Physics and Astronomy, The University of Tennessee, Knoxville, TN 37996, USA}
\affiliation{Quantum Condensed Matter Division and Shull-Wollan Center, Oak Ridge National Laboratory, Oak Ridge, TN 37831, USA}

\author{Scott A. Crooker}
\affiliation{National High Magnetic Field Laboratory, Los Alamos National Lab, Los Alamos, NM 87545, USA}

\begin{abstract}
Spontaneous rotational symmetry breaking arising from magnetic order can generate concomitant anisotropies and nematic phenomena in electronic properties, offering new routes toward magnetism-driven functionality. Here we demonstrate and directly image the nonvolatile control of nematic domains by magnetic field in the 2D triangular-lattice antiferromagnet \CTS{}, and reveal its connection to the underlying spin order. \CTS{} develops collinear (stripelike, single-\textbf{Q}) antiferromagnetism below 37K and unconventional noncoplanar (``distorted triple-\textbf{Q}'') spin order below 26.5K; both phases exhibit $M$-type ordering (wavevectors equal to half the reciprocal lattice vectors), and both support three nematic orientations related by $120^\circ$ rotation. Optical linear dichroism imaging and neutron diffraction studies show how in-plane magnetic fields train nematic domains, but \textit{only} in the triple-\textbf{Q} phase. Field-trained configurations persist in zero field, and remain up to 35K. Calculations trace this control to the special distorted character of the triple-\textbf{Q} state, and identify $M$-type antiferromagnets as promising platforms for magnetically-controllable nematicity. 
\end{abstract}

\maketitle

Nematic order in crystalline materials---the spontaneous breaking of lattice rotational symmetry---is actively studied across many correlated quantum materials, where it can intertwine with, e.g., magnetism and  superconductivity~\cite{hinkov2008, chu2010, chuang2010, lawler2010, fernandes2014, fradkin2015, ronning2017, fernandes2019, jiang2019, nie2022}. Currently, nematicity has sparked interest in the broad class of 2D van der Waals hexagonal magnets, where stripe-like antiferromagnetism breaks the threefold rotational ($C_{3z}$) symmetry of the underlying lattice and can trigger, through spin-charge or spin-lattice coupling, a concomitant electronic nematic order with three possible orientations related by $120^{\circ}$ rotation~\cite{little2020, zhang2021, hwangbo2024, sun2024, tan2024}. Such three-state ($Z_3$) nematicity has been identified in several hexagonal antiferromagnets (AFMs) including Fe$_{1/3}$NbS$_2$~\cite{little2020}, FePS$_3$~\cite{zhang2021, ni2022,zhang2022}, FePSe$_3$~\cite{hwangbo2024}, and NiPS$_3$~\cite{sun2024, tan2024}. It is likely no coincidence that these are all ``$M$-type'' AFMs, meaning the ordering wavevector \textbf{Q} equals half a reciprocal lattice vector and therefore lies at the edges (the $M$-points) of the hexagonal Brillouin zone. $M$-type AFM ordering renders the shortest possible real-space spin modulation, which for a single wavevector (single-\textbf{Q}, or ``1\textbf{Q}'') yields archetypal up-down-up-down spin modulation along \textbf{Q}. $M$-type ordering gives maximally inequivalent nearest-neighbor spin correlations along the three bond directions and hence a large nematic order parameter. 

An especially interesting setting ---particularly for nematicity--- arises in hexagonal AFMs hosting \textit{coherent superpositions} of multiple $M$-point orderings (multi-\textbf{Q} order). For example, equal superposition of all three symmetry-related wave vectors ($\mathbf{Q}_{1}$, $\mathbf{Q}_{2}$, $\mathbf{Q}_{3}$, oriented $120^{\circ}$ apart) can define a noncoplanar ``tetrahedral'' triple-\textbf{Q} (3\textbf{Q}) state, a spin texture hosting the densest possible magnetic skyrmion lattice and huge intrinsic scalar spin chirality~\cite{shindou2001,Martin2008}. Such states generate large topological Hall conductivity and have attracted significant attention~\cite{takagi2023, park2023, meng2025, park2025, kim2025, Xiong2025, luo2026, zhang2026, kirstein2026, kruppe2026, feng2025, farhang2026}. Crucially, however, if the $\mathbf{Q}_{1,2,3}$ modulation amplitudes are \textit{not} equal, the resulting 3\textbf{Q} magnetic order represents a distorted tetrahedron that also breaks $C_{3z}$ symmetry and can exhibit $Z_{3}$ nematicity. 

$M$-type AFMs are special: whereas conventional long-wavelength 3\textbf{Q} spin textures typically require magnetic fields for stabilization and emerge with equal modulation amplitudes~\cite{yu2010, Okubo12, Leonov2015, Hayami2016, Ozawa2017, takagi2018, Kurumaji2019} --- precluding nematicity --- $M$-type AFMs support multi-\textbf{Q} order at zero field whose modulation amplitudes can differ. In general, superposing multiple symmetry-related 1\textbf{Q} orderings causes the local spin magnitude to vary from site to site, so that maintaining a fixed spin amplitude requires additional spatial modulations (higher harmonics) which cost Heisenberg exchange energy~\cite{Harris06,Okubo12,Leonov2015,Batista_2016}. In contrast, the special commensurability of $M$-points with the lattice allows multiple modulations to be combined with continuously adjustable amplitudes while preserving the spin amplitude at every site. Consequently, $M$-type AFMs with single-, double-, and triple-$\mathbf{Q}$ orderings form a continuous manifold of degenerate ground states within the Heisenberg model~\cite{Martin2008}. Weaker interactions then select from this manifold a \emph{distorted} 3\textbf{Q} state whose unequal modulation amplitudes support spontaneous nematicity~\cite{kirstein2026}.

The triangular-lattice AFM \CTS{} provides an ideal platform to study $M$-type spin order and its interplay with nematicity.  In neighboring temperature ranges, it hosts either collinear 1\textbf{Q} stripe order or non-coplanar 3\textbf{Q} order~\cite{park2023,takagi2023}. Recent optical and transport studies established that \textit{both} phases exhibit $Z_3$ nematicity~\cite{kirstein2026, feng2025, kruppe2026}.  \CTS{} therefore allows to compare and contrast nematic phenomena arising from 1\textbf{Q} and 3\textbf{Q} spin order, within the same material.

Recently, an intriguing nonvolatile training of nematicity by in-plane magnetic fields $B$ was suggested by transport and magnetometry studies, likely originating from nematic domain repopulation~\cite{feng2025, choi2026}. However, these bulk-averaged probes leave the underlying domain dynamics and its microscopic connection to the magnetic order largely unresolved. Here, we spatially image the field-driven evolution of nematic domains and develop a microscopic theory, to identify this novel functionality uniquely with the distorted 3\textbf{Q} state. We combine linear dichroism (LD) imaging, electrical transport, and neutron diffraction to directly connect field-tunable $Z_3$ nematicity in \CTS{} to its magnetic order. Crucially, field-training of nematic domains occurs \textit{only} in the 3\textbf{Q} phase and not in the 1\textbf{Q} phase.  Moreover, the domain evolution proceeds through continuous conversion rather than conventional domain-wall motion. The trained domain pattern persists even after $B$$\rightarrow$0, up to an irreversibility temperature $T^{*}$, and the original nematic pattern returns after thermal cycling.

A detailed theoretical analysis reveals that the distorted 3\textbf{Q} state generates a field--nematic coupling that is absent in the 1\textbf{Q} phase, explaining why field-trainability is phase-selective. The distorted 3\textbf{Q} state emerges over a surprisingly wide range of easy-axis anisotropy (relative to four-spin interactions), and is therefore anticipated to arise broadly within the family of $M$-type AFMs.

These findings highlight a key distinction: In $Z_3$ nematic AFMs studied to date ---all hosting conventional 1\textbf{Q} order--- nematic control was achieved through external strains or electrical currents~\cite{little2020, hwangbo2024, nair2020}, which directly perturb electronic properties. By contrast, in-plane $B$ controls the nematic director in \CTS{}, directly via the 3\textbf{Q} spin texture and its unusual domain-conversion dynamics. Together, these results establish the distorted 3\textbf{Q} state as a novel platform in which $Z_{3}$ nematicity is not only an emergent broken symmetry but also a persistently field-tunable degree of freedom. 

\begin{figure*}[t]
\includegraphics[width=.9\textwidth]{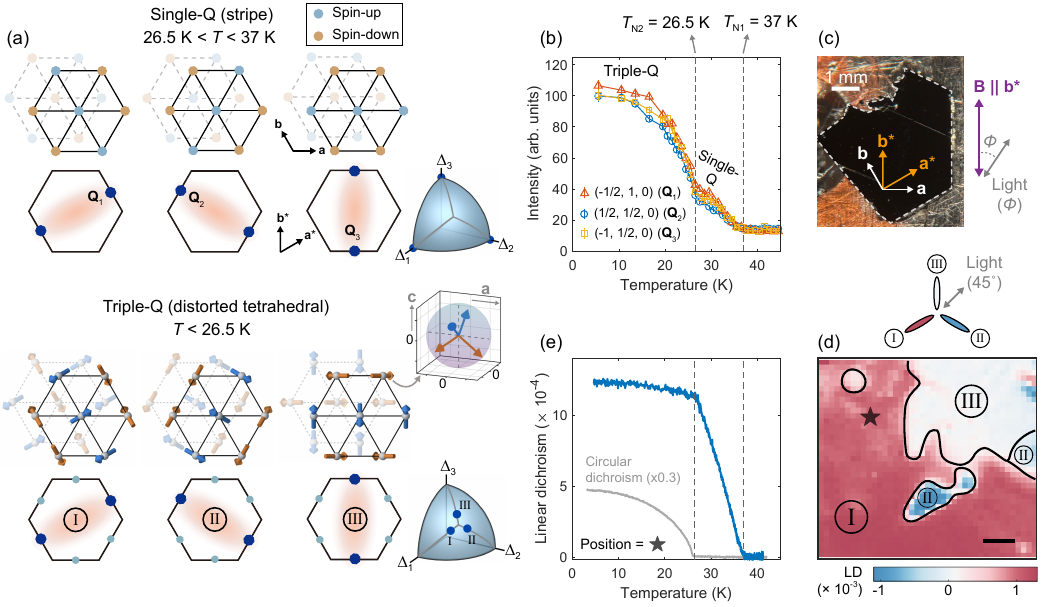} 
\caption{\label{Fig:basic}(a) Real- and momentum-space schematics of collinear single-\textbf{Q} (``1\textbf{Q}''; stripelike) antiferromagnetic (AFM) domains, and of non-coplanar distorted triple-\textbf{Q} (``3\textbf{Q}'') AFM domains, in the layered triangular-lattice AFM \CTS{}. Both break the crystal's $C_{3z}$ symmetry, leading to discrete $Z_{3}$ nematicity of the magnetic order, and concomitant in-plane anisotropies of electronic and optical properties including linear dichroism (LD). The three AFM ordering wave vectors ($\mathbf{Q}_1$, $\mathbf{Q}_2$,  $\mathbf{Q}_3$) lie at the $M$-points (edges) of the hexagonal Brillouin zone and are related by 120$^\circ$ rotation. Their modulation amplitudes are $\Delta_1$, $\Delta_2$, and $\Delta_3$.  (b) Temperature dependent neutron diffraction intensities of the three AFM Bragg peaks. 1\textbf{Q} (stripe) AFM order emerges below $T_{\mathrm{N1}}$=37\,K, and distorted 3\textbf{Q} AFM order develops below $T_{\mathrm{N2}}$=26.5K~\cite{takagi2023, park2023, park2025}. (c) A \CTS{} sample, with axes indicated. Magnetic fields $B$ are applied in-plane along $\mathbf{b^*}$ ($\parallel \mathbf{Q}_3$). Normally-incident 650nm light is modulated between linear and cross-linear polarization (at angles $\phi$ and $\phi + 90^\circ$ with respect to $\mathbf{b^*}$), and LD is the normalized difference of reflected intensities, $(I_\phi - I_{\phi + 90^\circ})/(I_\phi + I_{\phi + 90^\circ})$. The LD signal varies as $\mathrm{cos}[2(\phi - \theta_n)]$, where $\theta_n$ is the nematic director orientation. (d) Real-space LD image at 15\,K, directly revealing $Z_{3}$ nematic domains.  Here, $\phi = 45^\circ$, so that type-I, II, and III domains give positive, negative, and zero LD signal respectively. Scale bar: 150$\mu\mathrm{m}$. (e) Temperature dependent LD (using $\phi=60^{\circ}$), measured at a fixed spot (the black star in domain I), revealing the emergence of LD and therefore nematicity at $T_{\mathrm{N1}}$. Also shown is the circular dichroism, which tracks the topological Hall conductivity that emerges in the 3\textbf{Q} phase below $T_{\mathrm{N2}}$.}
\end{figure*}

\CTS{} hosts 2D triangular lattices of Co$^{2+}$ spins intercalated within the van der Waals gaps of 2$H$-TaS$_2$. As Fig.~\ref{Fig:basic}(a) depicts, it undergoes two AFM transitions upon cooling: first into a collinear 1\textbf{Q} stripe phase below $T_{\mathrm{N1}}$=37\,K, and then into a noncoplanar 3\textbf{Q} phase below $T_{\mathrm{N2}}$=26.5\,K~\cite{takagi2023, park2023, park2025}. The latter realizes the shortest-wavelength skyrmion crystal and generates large Hall conductivity (despite vanishing magnetization)~\cite{park2022}, due to scalar spin chirality that acts as an emergent magnetic flux.  Consequently, \CTS{} attracts considerable interest for topological Hall physics~\cite{takagi2023,park2023} and AFM spintronics~\cite{kim2025, Xiong2025, zhang2026}.

Besides topological phenomena, optical and electronic signatures of $Z_{3}$ nematicity in \CTS{} were recently revealed ~\cite{kirstein2026,feng2025,kruppe2026}. These signatures emerge at the onset of 1\textbf{Q} AFM order at \TNo{}~\cite{kirstein2026}, as expected because stripe-like AFM order necessarily breaks $C_{3z}$ symmetry, analogous to other hexagonal stripe antiferromagnets~\cite{little2020,nair2020,zhang2021,ni2022,zhang2022,
hwangbo2024,sun2024}. More remarkable in \CTS{} is the continued existence of nematicity in the 3\textbf{Q} phase below \TNt{}, indicating that $C_{3z}$ symmetry remains broken even in this noncoplanar topological phase. 

To describe which 3\textbf{Q} states break rotational symmetry, we consider general spin configurations formed from the three $M$-point modulations with fixed spin length at every site, parametrized as

\begin{equation}
\mathbf{S}(\mathbf{r})
=
\sum_{\nu=1}^{3}
\Delta_{\nu}\,\hat{\mathbf e}_{\nu}
\cos(\mathbf{Q}_{\nu}\cdot\mathbf{r}),
\; \;
\hat{\mathbf e}_{\mu}\cdot\hat{\mathbf e}_{\nu}
=
\delta_{\mu\nu},
\;\;
\sum_{\nu=1}^{3}\Delta_{\nu}^{2}=S^{2}
\label{eq:manifold}
\end{equation}

\noindent where $\Delta_{\nu}$ and $\hat{\mathbf e}_{\nu}$ are the amplitude and polarization of the spin modulation at $\mathbf{Q}_{\nu}$. Equation~\eqref{eq:manifold} defines a ``$S^2$ manifold'' of constant energy,  represented as a spherical surface in $(\Delta_1,\Delta_2,\Delta_3)$ space [see Fig.~\ref{Fig:basic}(a)]. Points on this surface with one, two, or three nonzero amplitudes represent 1\textbf{Q}, 2\textbf{Q}, or 3\textbf{Q} configurations. For classical Heisenberg AFMs with $M$-type ordering, all points on this manifold are degenerate.

Because the equal-amplitude condition $\Delta_{1}$=$\Delta_{2}$=$\Delta_{3}$ uniquely preserves $C_{3z}$ symmetry, the experimentally observed nematicity identifies the low-temperature phase (\Tb{}) as a 3\textbf{Q} state with \textit{unequal} modulation amplitudes. Specifically, this state has $\Delta_i>\Delta_j=\Delta_k$, as established recently~\cite{kirstein2026}, and corresponds in real space to a ``distorted tetrahedral'' spin arrangement carrying both spin chirality \textit{and} a nematic director~\cite{kirstein2026,kruppe2026,haldar2021}. Thus, in \CTS{} both 1\textbf{Q} and the distorted 3\textbf{Q} phases break $C_{3z}$ symmetry, giving three nematic orientations, each characterized by a  dominant wavevector ($\mathbf{Q}_1$, $\mathbf{Q}_2$, or $\mathbf{Q}_3$). These domains, related by 120$^\circ$ rotation, are labeled type-I, II, and III [see Fig.~\ref{Fig:basic}(a)].

Figure~\ref{Fig:basic}(b) shows the temperature-dependent neutron diffraction intensities in \CTS{} at $B$=0, for the $\mathbf{Q}_{1,2,3}$ magnetic Bragg peaks. The two AFM phase transitions at \TNo{} and \TNt{} are readily apparent. In this crystal, comparable intensities between \TNo{} and \TNt{} indicate similar populations of the three 1\textbf{Q} stripe domains, which evolve below \TNt{} into distorted 3\textbf{Q} domains containing all three modes but retaining the same dominant $\mathbf Q$.

To directly visualize nematic domains and monitor their evolution in magnetic field, we employ optical linear dichroism (LD) imaging. Figure~\ref{Fig:basic}(c) shows a \CTS{} crystal mounted in a 7T optical cryostat, with crystal axes labeled.  In-plane magnetic fields $B$ are applied along the $\mathbf{b^*}$ direction ($\parallel$$\mathbf{Q}_3$). LD measures the normalized intensity difference of reflected light between two orthogonal linear polarizations at angles $\phi$ and $\phi+90^\circ$ with respect to $\mathbf{b^*}$ (see caption). It therefore probes the in-plane anisotropy of optical conductivity. Rastering the 15$\mu$m probe spot provides spatially-resolved images of nematic domains (see Methods, Supporting Note~S1). Figure~\ref{Fig:basic}(d) shows a LD image acquired in the 3\textbf{Q} phase at 15K, directly revealing the $Z_3$ domains. 

Fig.~\ref{Fig:basic}(e) shows the temperature-dependent LD signal at a fixed location within the type-I domain (black star in the image). Linear dichroism---a reporter of in-plane symmetry breaking and nematic order---emerges at $T_{\mathrm{N1}}$=37K, in line with the neutron data. The LD signal increases upon cooling through the 1\textbf{Q} phase and saturates in the distorted 3\textbf{Q} phase below \TNt{}, consistent with previous reports~\cite{kirstein2026}.

\begin{figure*}[t]
\includegraphics[width=.9\textwidth]{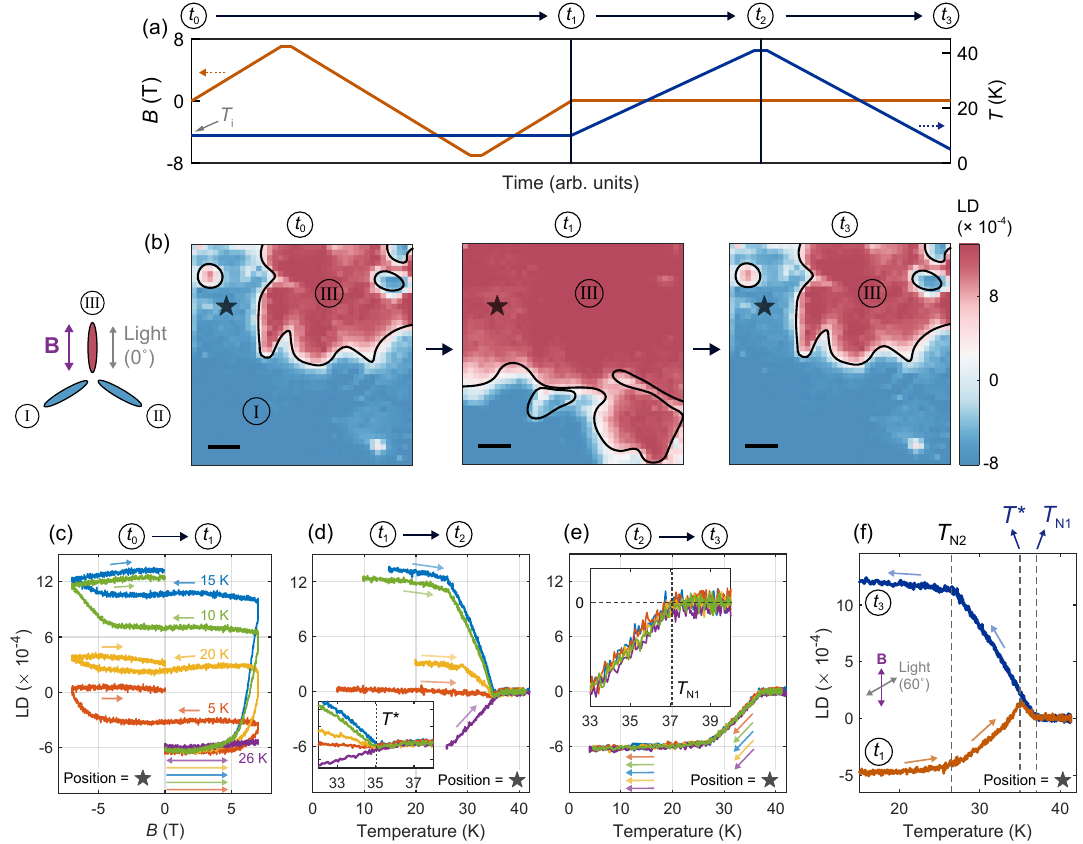} 
\caption{\label{Fig:MLD} Imaging the persistent magnetic field ($B$) training and reversible temperature ($T$) control of $Z_{3}$ nematic domains in \CTS{}. (a) The experimental protocol combines $B$ and $T$ cycling. Key time points are: ``$t_0$" (initial; $T=T_i$ and $B=0$), ``$t_1$" (after cycling $B$), ``$t_2$" (after warming to 42K), and ``$t_3$" (after cooling back to 4K). (b) 15K LD images acquired at $t_0$, $t_1$, and $t_3$, using light polarized at $\phi =0^\circ$ ($\parallel$ \textbf{Q}$_3$, so that type-III domains give large positive signal while type-I and II domains give equal negative signal). Lines mark domain boundaries. Following $B$ cycling, additional regions of type-III order form, and \textit{remain}. Scale bars: 150$\mu\mathrm{m}$. (c) Magnetic field dependence of the LD signal (i.e., $t_{0} \rightarrow t_1$) measured at a fixed position (black star in the images), at different $T_i$. The $B$-induced changes persist even after $B \rightarrow 0$. (d) LD versus $T$, measured immediately after $B$ cycling, while warming from $T_i$ to 42K (i.e., $t_{1} \rightarrow t_2$). All curves converge at $T^* \simeq$35K. (e) LD versus $T$ upon subsequent cooling ($t_2\rightarrow t_3$). All curves show the same onset of LD, and therefore nematicity, at $T_{\mathrm{N1}}$=37K. (f) LD from a different temperature cycle ($t_{1} \rightarrow t_3$), measured using $\phi =60^\circ$ (Fig.~S1 shows the corresponding images).}
\end{figure*}

LD images directly reveal a nonvolatile tunability of the $Z_3$ nematic domains by $B$.  The measurement protocol [Fig.~\ref{Fig:MLD}(a)] has four steps: (i) initial imaging at temperature $T_i$ (at time $t_0$, at $B$=0), (ii) isothermal magnetic field cycling (here, from $B$=0$\rightarrow$+7$\rightarrow$-7$\rightarrow$0T, ending at $t_1$), (iii) a zero-field thermal ramp into the paramagnetic phase ($\approx$42\,K, ending at $t_2$), and (iv) recooling to base temperature ($t_3$).

Figure~\ref{Fig:MLD}(b) shows LD images acquired at $t_0$, $t_1$ and $t_3$, using light polarization $\phi$=0$^\circ$ (i.e., $\parallel B \parallel \mathbf{b}^*$). At $t_0$, the same domain pattern as in Fig.~\ref{Fig:basic}(d) is observed, although the LD signals differ because $\phi$ is different. A type-III nematic domain appears in the upper-right region. However, after cycling $B$, the second image reveals that the type-III domain has grown markedly and --crucially-- this trained domain configuration  remains (persists) in zero field. After the thermal cycle ($t_1 \rightarrow t_3$), the original domain pattern at $t_0$ is recovered. This behavior reproduces across subsequent thermal cycles: the domain configuration is robustly pre-determined, likely by intrinsic strain fields, and is restored upon cooling from the paramagnetic state in zero field. Similarly, the field-trained configuration at $t_1$ is the same across independent field cycling. The same trends were observed using different $\phi$ (see Fig.~S1). This dual reproducibility of both original and trained nematic states constitutes a nonvolatile and reversible antiferromagnetic memory.

\begin{figure*}[t]
\includegraphics[width=.9\textwidth]{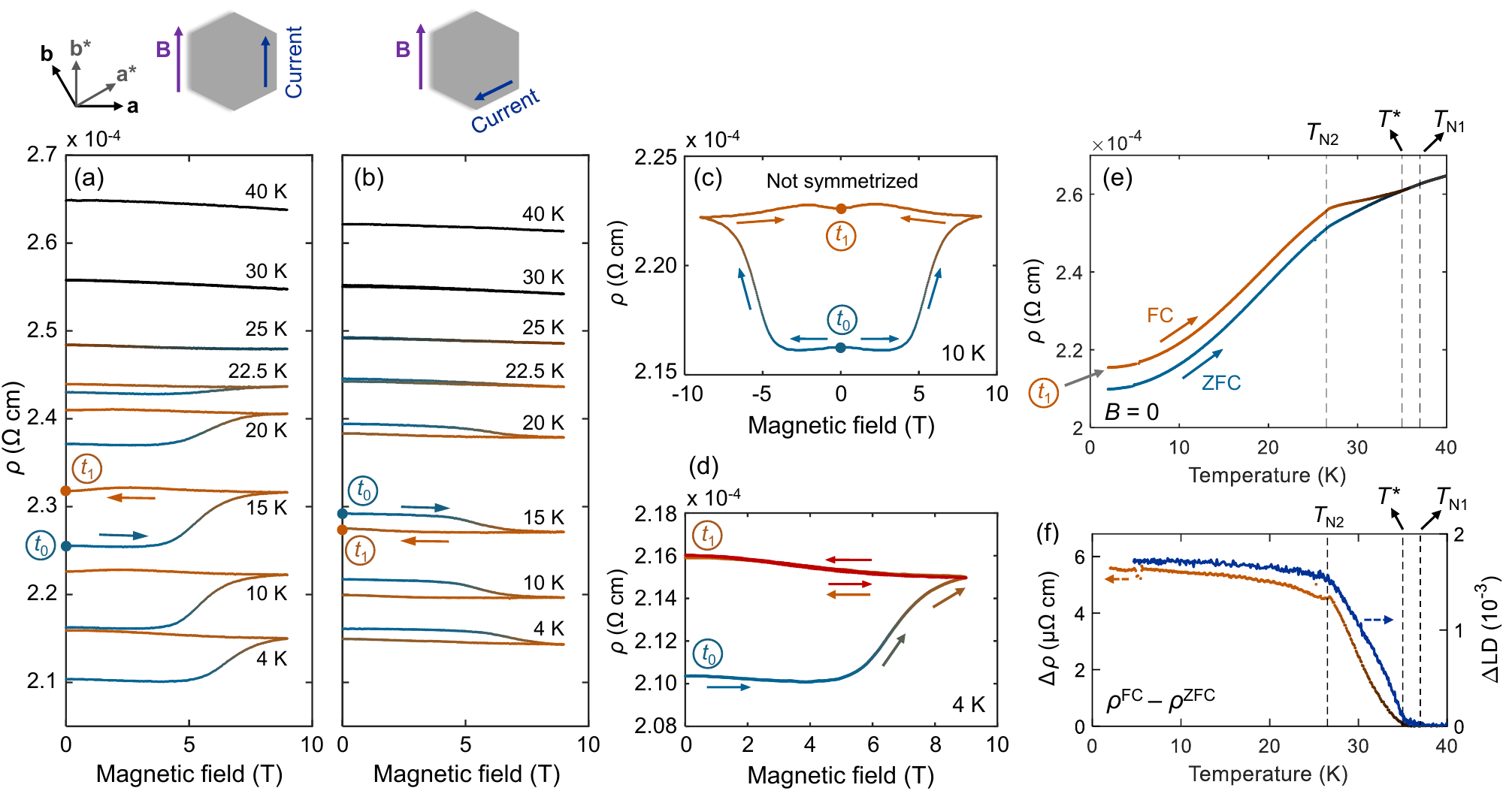} 
\caption{\label{Fig:resistivity} Longitudinal resistivity ($\rho$) studies. (a)--(b) $\rho$ versus in-plane field $B$ (0$\rightarrow$+9$\rightarrow$0T), for two current orientations at different $T_i$, beginning from $t_0$. (c) $\rho(B)$ for both positive and negative field training. (d) $\rho(B)$ with an additional field cycle from 0$\rightarrow$+9$\rightarrow$ 0T (red lines). After the initial training, no further hysteresis exists. (e) $\rho$ vs. increasing temperature from 2\,K to 100\,K, at $B$=0, measured after zero-field cooling (ZFC, blue) and after 9\,T field cooling  from 40\,K (FC, orange). The orange curve therefore shows $\rho (T)$ in the metastable, field-trained state. (f) Orange line shows the difference between the two curves in (e). Blue line shows the difference of trained and untrained LD [adapted from Fig.~\ref{Fig:MLD}(f)]. This plot highlights the metastable \textit{changes} in resistivity and LD ($\Delta \rho$ and $\Delta$LD) due to field training; both vanish above $T^*\simeq$35\,K.}
\end{figure*}

The fields and temperatures over which nematic domain training occurs are revealed in Figs.~\ref{Fig:MLD}(c)--(e), where the LD at a fixed location (the black star) is tracked as $B$ and $T$ are cycled. This location is initially a type-I nematic state, but changes to a type-III state after field cycling, and returns to type-I after thermal cycling. Figure~\ref{Fig:MLD}(c) shows the measured LD as $B$ is cycled ($t_0 \rightarrow t_1$), at different $T_i$. Irreversible changes are observed, with LD changing continuously in the 5-7T range, from an initially negative value indicating type-I nematic order, toward larger positive values that indicate type-III order [see the Fig.~\ref{Fig:MLD}(b) color scale].  Crucially, field-training occurs \textit{only} in the low-temperature 3\textbf{Q} phase, whereas at 26K (and above), in the 1\textbf{Q} phase, $B$ has no effect. Note that the $\pm$7T field is not sufficient to fully convert type-I to type-III nematicity, as confirmed later. Note also that some regions are not persistently trained by $B$, likely due to larger intrinsic strains, discussed below.

These data provide key insights into the \textit{dynamics} of domain training. In contrast to bulk measurements that average over entire samples, LD probes a small $\sim$15$\mu$m spot, much less than the observed domain size.  One might therefore expect an abrupt jump in the LD signal if training involves an expanding domain wall moving through the detection spot. Instead, the LD signals evolve gradually over a several teslas, indicating that regions of the sample undergo continuous reorientation of the local nematic director, presumably by smoothly changing the dominant modulation component of the underlying 3\textbf{Q} texture from $\mathbf{Q}_{\mathrm{1}}$ to $\mathbf{Q}_{\mathrm{3}}$ (discussed below).
 
Temperature-dependent LD measured immediately after field training [from $t_1 \rightarrow t_2$; see Fig.~\ref{Fig:MLD}(d)] reveals an additional temperature scale governing its metastability. While warming the field-trained state from $T_i$ up to 42K ($t_1 \rightarrow t_2$), Fig.~\ref{Fig:MLD}(d) reveals that the trained LD signal persists well above $T_{\mathrm{N2}}$ and into the 1\textbf{Q} phase, but reverts to its pretraining value above $T^*$$\approx$35K [inset, Fig.~\ref{Fig:MLD}(d)]. This is less than the 1\textbf{Q} ordering temperature $T_{\mathrm{N1}}$=37\,K at which nematicity emerges. Finally, Fig.~\ref{Fig:MLD}(e) shows that upon final cooling ($t_2 \rightarrow t_3$), \textit{all} curves show equivalent LD signal re-emerging at $T_{\mathrm{N1}}$ and reaching the original value measured at $t_0$, consistent with full restoration of the original nematic configuration. These distinct temperatures appear clearly in Fig.~\ref{Fig:MLD}(f), which shows a different thermal cycle of a trained state ($t_{1}\rightarrow t_3$) at a nearby position using $\phi$=60$^{\circ}$.

\begin{figure*}[t]
\includegraphics[width=.9\textwidth]{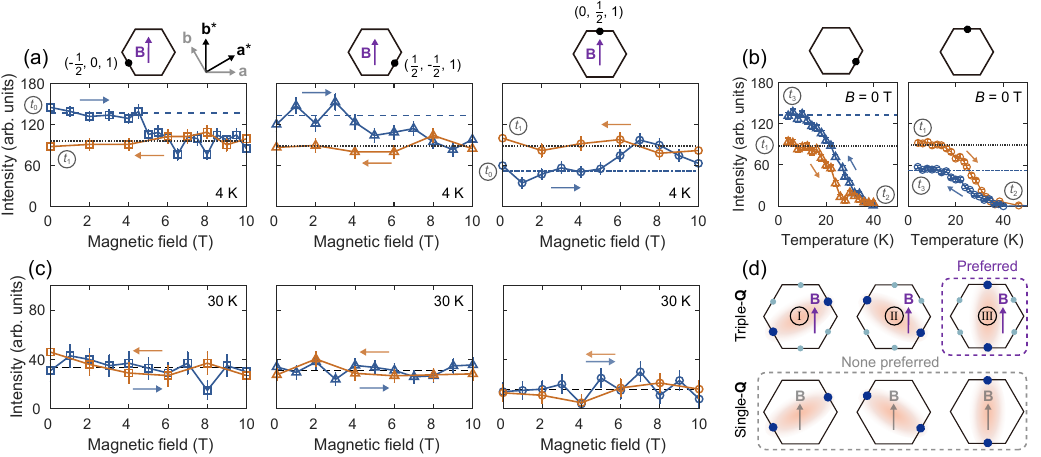} 
\caption{\label{Fig:neutron}(a) Field-dependent neutron diffraction intensities of the three AFM Bragg peaks, in the distorted 3\textbf{Q} phase (4K), as $B$ is cycled from $0 \rightarrow 10 \rightarrow 0$\,T (i.e., from $t_0\rightarrow t_1$). In this sample, the three peaks have different initial intensities indicating unequal nematic domain populations. The intensity of the Bragg peak aligned along $B$ increases, while the other two decrease. The changes are nonvolatile; persisting even after $B \rightarrow 0$. (b) Temperature dependence of the (1/2, -1/2, 1) and (0, 1/2, 1) Bragg peak intensities [$\equiv \mathbf{Q}_{2}$ and $\mathbf{Q}_{3}$]
measured after $B$ cycling. Both warming ($t_1\rightarrow t_2$; orange) and cooling ($t_2\rightarrow t_3$; blue) curves are shown. After thermally cycling, the original intensities are recovered, demonstrating reversibility and consistency with the LD data. (c) Same as (a), but in the collinear 1\textbf{Q} phase (30K). No variation with $B$ is observed. (d) Schematic of the neutron diffraction results. The 3\textbf{Q} domain with dominant orientation aligned along $B$ is preferentially formed and stabilized. }
\end{figure*}

These observations carry several implications. First, the onset of LD and therefore nematicity coincides with $T_{\mathrm{N1}}$=37K, confirming its direct connection to stripe-like AFM order. Second, $T^*$ marks the temperature below which field-trained nematicity persists: between $T^*$ and $T_{\mathrm{N1}}$, metastable nematic order reverts to its original configuration, which likely depends on internal strains.  And finally, although field-training of nematicity requires the distorted 3\textbf{Q} state, the trained configuration is robust and survives well into the 1\textbf{Q} phase (up to $T^*$).

Longitudinal resistivity ($\rho$) measurements (Fig.~\ref{Fig:resistivity}) provide complementary confirmation of the field-training effects. Figures~\ref{Fig:resistivity}(a,b) show $\rho(B)$ using different current orientations, starting (at $t_0$) from different $T_i$. As $B$ cycles from 0$\rightarrow$+9$\rightarrow$0T, $\rho (B)$ exhibits hysteresis, consistent with persistent changes in the nematic domain populations. The other orientation shows changes of opposite sign, consistent with recent magnetotransport studies of \CTS{}~\cite{feng2025}. Similar to the LD, the hysteresis occurs \textit{only} within the low-temperature 3\textbf{Q} phase, and is absent in the 1\textbf{Q} phase. The training effect is symmetric in $B$ [Fig.~\ref{Fig:resistivity}(c)], and saturates at 8-9T, consistent with the LD measurements where signals were still evolving toward their fully-trained value at the 7T maximum field; \textit{cf.} Fig.~\ref{Fig:MLD}(c). Once trained, additional field cycling produces no further hysteresis [Fig.~\ref{Fig:resistivity}(d)]. Figures~S2 and S3 summarizes the field scales for training, and magnitudes of the resistivity and LD changes.

The temperature dependence of $\rho$ also corroborates the LD data. Figure~\ref{Fig:resistivity}(e) compares $\rho(T)$ at $B$=0, after zero-field cooling and after 9\,T field cooling from 40\,K (Fig.~S4 shows $\rho(T)$ during field cooling). Their \textit{difference}, $\Delta\rho(T)$, shown in Fig.~\ref{Fig:resistivity}(f), is nonzero only below $T^*$$\approx$35K and agrees with the difference between trained and untrained LD shown in Fig.~\ref{Fig:MLD}(f). We emphasize that $\Delta\rho(T)$ captures the persistent \emph{change} in nematicity induced by field training, not the nematic order itself. Hence, its onset at $T^*$ rather than \TNo{} fully supports the LD results that identify $T^*$ as the persistence limit of metastable trained domains.

Finally, we validate the LD and resistivity results with direct measurements of the AFM order parameter using single-crystal neutron diffraction. We measure the $\mathbf{Q}_{1,2,3}$ AFM Bragg peaks using the same protocols employed in the LD experiments. While neutron diffraction provides spatially-averaged signals, it nonetheless offers direct insight into magnetic domain populations. Figure~\ref{Fig:neutron}(a) shows the Bragg intensities as $B$ ($\parallel\mathbf{b}^*$) is cycled from 0$\rightarrow$10$\rightarrow$0T, in the 3\textbf{Q} phase at 4K. This measurement differs from Fig.~\ref{Fig:basic}(b) in crystal, instrument, and peak selection (see Supporting Note~S1 and Fig.~S5). Here, the three peaks have markedly different initial intensities, indicating unequal magnetic domain populations.

With applied $B$, the (0, 1/2, 1) diffraction peak grows over the 5--8T range, while the other two peaks lose intensity, demonstrating field-driven domain repopulation. The favored domain has dominant wavevector along $B$, and the trained intensities persist even after $B$$\rightarrow$0. In contrast, when the same field cycle is performed in the 1\textbf{Q} phase at 30\,K [Fig.~\ref{Fig:neutron}(c)], no changes are observed. The temperature evolution after field training [Fig.~\ref{Fig:neutron}(b)] also parallels the LD and resistivity data: upon warming into the paramagnetic phase and recooling, the original Bragg intensities are restored. These similar trends validate the LD and resistivity results. We note that related measurements reported in Ref.~\citenum{park2023} showed no field dependence; however those field scans did not include initialization via thermal cycling (the history dependence was not recognized then), and thus probed an already-trained state (see Supporting Note~S2). 

\begin{figure*}[t]
\includegraphics[width=.9\textwidth]{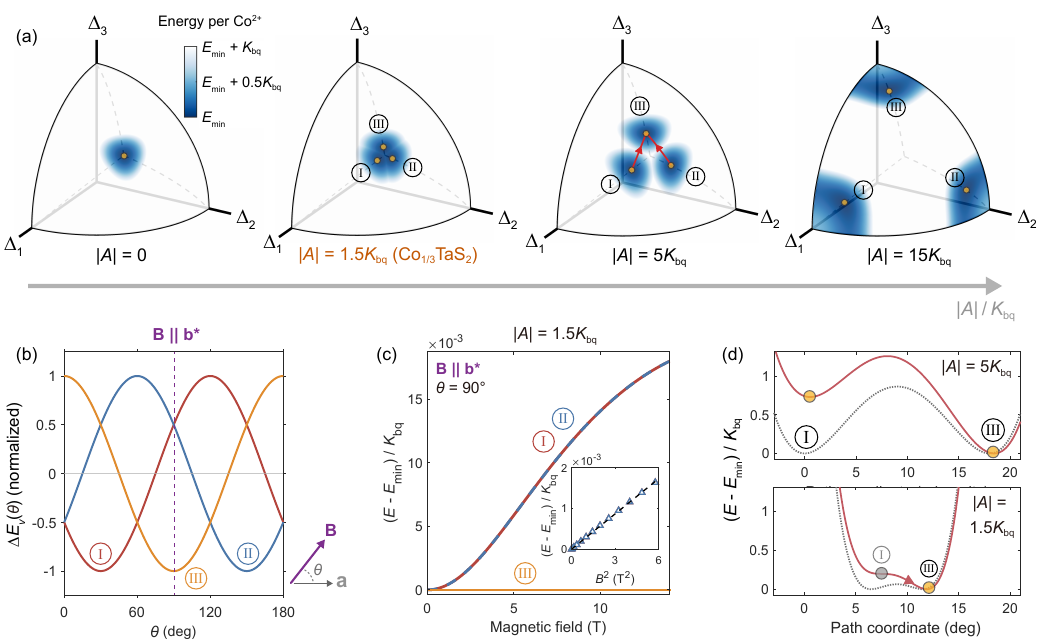} 
\caption{\label{Fig:theory}(a) Energy landscape at $T$=0 of the spin Hamiltonian of Co$_{1/3}$TaS$_2$ on the spherical  $S^{2}$ manifold spanned by the $M$-point modulation amplitudes $(\Delta_{1}, \Delta_{2}, \Delta_{3})$, for increasing easy-axis anisotropy $|A|$ (in units of the four-spin interaction $K_{\mathrm{bq}}$). Orange circles depict minima, corresponding to the distorted 3\textbf{Q} domains I, II, and III. The case $|A| = 1.5K_{\mathrm{bq}}$ applies to Co$_{1/3}$TaS$_2$. Red arrows depict domain-conversion paths toward domain III for $\mathbf B\parallel \mathbf{b^*}$ ($\parallel \mathbf{Q}_{3}$). [Note that the value $|A| = K_{\mathrm{bq}} = 0.06J_{1}$ used previously~\cite{kirstein2026, park2025} includes a quantum renormalization, which rescales~\cite{dahlbom2025} $A$ and $K_{\mathrm{bq}}$ by $2/3$ and $4/9$ for spin-3/2. In the classical description adopted here for transparency, the equivalent values are $K_{\mathrm{bq}} = 0.0267J_{1}$ and $|A| = 1.5K_{\mathrm{bq}}$].
(b) Normalized field-induced energy change of the distorted 3\textbf{Q} domains versus the in-plane field angle $\theta$, measured from the $a$ axis. (c) Domain energies versus $B$ ($\parallel \mathbf{b^*}$), with the zero of energy set to domain III; domains I and II remain degenerate. Inset: domain I and II energies versus $B^{2}$. (d) Energy profiles along the I--III domain-conversion path [red lines in (a)] for strongly and weakly distorted 3\textbf{Q} orders. Dotted and red lines represent schematic energy profiles at $B = 0$ and $B \neq 0$, respectively. The path coordinate is given as the angular distance (in degrees) on the $S^{2}$ manifold. Orange circles denote field-favored minima.}
\end{figure*}

To identify the microscopic origin of these observations, we analyze the multi-$\mathbf{Q}$ manifold of $M$-point magnetic orders using the spin Hamiltonian established for \CTS{}~\cite{park2025, kirstein2026}:
\begin{eqnarray}
\mathcal{H}
&=&
\sum_{i<j}J_{ij}\mathbf{S}_{i}\cdot\mathbf{S}_{j}
+
K_{\mathrm{bq}}\sum_{\langle ij\rangle}
(\mathbf{S}_{i}\cdot\mathbf{S}_{j})^{2}
\nonumber \\
&+&
A\sum_i(S_i^z)^2
+
\mathcal{H}_{\pm\pm}
-
g\mu_{\mathrm B}\mathbf{B}\cdot\sum_i\mathbf{S}_i
\label{eq:spin_hamiltonian}
\end{eqnarray}

Here, $K_{\mathrm{bq}}>0$ is the biquadratic four-spin interaction, $A<0$ is the easy-axis anisotropy, and the bond-dependent exchange is

\begin{equation}
\mathcal{H}_{\pm\pm}
=
J_{\pm\pm}
\sum_{\langle ij\rangle_{\alpha}}
\left(
\gamma_{\alpha}S_i^{+}S_j^{+}
+
\gamma_{\alpha}^{*}S_i^{-}S_j^{-}
\right)
\label{eq:H_pm_pm}
\end{equation}
where $S_i^\pm=S_i^x\pm iS_i^y$, $\gamma_\alpha\in\{1,\omega,\omega^2\}$, and $\omega=e^{2\pi i/3}$. The correspondence between $\gamma_\alpha$ and the bond directions follows the lattice convention [Fig.~\ref{Fig:basic}(a)].

The interaction strengths follow the hierarchy
$
J_1\sim J_{c1}
\gg K_{\mathrm{bq}}\sim |A|
\gg J_{\pm\pm},
$
where $J_1$ and $J_{c1}$ are the dominant nearest-neighbor intralayer and interlayer Heisenberg exchanges. The energy scales are ${\mathcal O}(1\,\mathrm{meV})$, ${\mathcal O}(0.03\,\mathrm{meV})$, and ${\mathcal O}(10^{-3}\,\mathrm{meV})$, respectively. $J_1$ and $J_{c1}$ select the $M$-point manifold, $K_{\mathrm{bq}}$ and $A$ determine where the ground state lies between the 1\textbf{Q} and symmetric 3\textbf{Q} limits, and $J_{\pm\pm}$ locks the spin texture to the lattice. This Hamiltonian captures the known phase diagram of \CTS{}: a 3$\mathbf{Q}$ ground state with coexisting nematicity and spin chirality at \Tb{}, a 1\textbf{Q} stripe phase at \Ti{}, and suppression of nematicity by out-of-plane field~\cite{kirstein2026, feng2025, park2025, takagi2023, park2023}.

Within the $M$-point manifold introduced in Eq.~\eqref{eq:manifold}, $A<0$ favors collinear 1$\mathbf{Q}$ order, while $K_{\mathrm{bq}}>0$ favors symmetric 3$\mathbf{Q}$ order. Their competition produces three distorted 3$\mathbf{Q}$ minima satisfying $\Delta_i>\Delta_j=\Delta_k$ [Fig.~\ref{Fig:theory}(a)]. Within this model, this phase is stable over the remarkable range of $0<|A|<8S^2K_{\mathrm{bq}} \equiv 18K_{\mathrm{bq}}$ (see Supporting Note~S4). Thus, $|A| \approx 1.5K_{\mathrm{bq}}$ places \CTS{} in the weakly distorted regime, where shallow barriers separate the three energy minima.

This framework explains why in-plane $B$ controls distorted 3$\mathbf{Q}$ domains but \textit{not} 1$\mathbf{Q}$ domains. In the latter, spins are collinear along $\hat{c}$ and acquire only a small uniform canting when $B\neq0$. All three 1$\mathbf{Q}$ domains experience the same canting and energy change, $\frac{1}{2}\chi_\perp B^2$, where $\chi_\perp$ is the transverse susceptibility. Applied $B$ does not lift their degeneracy to leading order in $J_{\pm\pm}B^2$. Higher-order contributions are not symmetry-forbidden but are parametrically smaller.

In contrast, distorted 3$\mathbf{Q}$ states contain in-plane spin components locked to the lattice by $J_{\pm\pm}$ [see Fig.~\ref{Fig:basic}(a)]. Bond-dependent exchange generates quadratic energy shifts that \textit{do} depend on domain orientation. The energy splitting relative to the domain average is

\begin{equation}
\Delta E_{\nu}(B,\theta)= C(r)B^2\cos[2(\theta-\theta_\nu)] +\mathcal{O}(B^4),
\label{eq:field_nematic_coupling}
\end{equation}

\noindent where $\theta$ is the angle between $B$ and the $\mathbf{a}$-axis [see Fig.~\ref{Fig:theory}(b)]. The nematic director orientations $\theta_\nu=120^\circ$, $240^\circ$, and $0^\circ$ for $\nu=1$, 2, and 3. $C(r)=-\lambda(r)\mathcal N_0(r)$ is the coefficient of the domain-dependent quadratic field response, combining the field--nematic coupling with the magnitude of the bond nematicity (see Supporting Note S3). It is proportional to $J_{\pm\pm}$ and depends on the spin texture's distortion, quantified as $r\equiv{\Delta_{j}}^2/{\Delta_{i}}^2$ where $\Delta_{i}$ is the dominant modulation and $\Delta_{j}<\Delta_{i}$. $C(r)>0$ for the 3$\mathbf{Q}$ phase of \CTS{}, but vanishes in the 1$\mathbf Q$ limit. Numerical energy minimization for $\mathbf{B}\parallel \mathbf{b^*}$ confirms the quadratic energy splitting [Fig.~\ref{Fig:theory}(c)] and shows that applied field favors the 3$\mathbf{Q}$ domain with dominant wavevector $\parallel \mathbf B$, consistent with experimental results.

The energy landscape shown in Fig.~\ref{Fig:theory}(d) depicts the field-induced conversion and its nonvolatility. At $B$=0, the three minima are degenerate and separated by energy barriers (in real samples, this degeneracy can be weakly lifted by intrinsic local strain; see below). $\mathbf B\parallel \mathbf{b^*}$ tilts this landscape through Eq.~\eqref{eq:field_nematic_coupling}, favoring domain III and providing low-energy paths along which the local spin texture can deform continuously, consistent with the gradual field evolution of the measured LD. Removing $B$ restores the original landscape, allowing the barriers to trap the trained configuration and produce a memory effect.

Weak distortion ($r$$\approx$1) is particularly favorable for field training because the three minima remain nearby and the barriers are shallow (see Supporting Note~S5). As the system approaches the 1$\mathbf{Q}$ boundary (by larger $|A|$ in our model), the minima separate, barriers grow, and field--nematic coupling decreases as in-plane spin components disappear [Fig.~\ref{Fig:theory}(d)]. The weakly distorted state realized in \CTS{} therefore combines finite $Z_{3}$ nematicity with conversion achievable at laboratory-scale magnetic fields.

To summarize, our combined LD, transport, and neutron measurements demonstrate that field-training of nematic domains in \CTS{} occurs \textit{exclusively} in the low-temperature distorted 3\textbf{Q} phase, and a minimal spin model captures its microscopic magnetic origin.  The training persists even after $B$$\rightarrow$0 and  remains up to $T^{*}$, slightly less than $T_{\mathrm{N1}}$ where nematicity itself emerges. Field-tunability originates from the special character of the distorted 3\textbf{Q} spin texture: Conventional non-coplanar 3\textbf{Q} orders (where $\Delta_1$=$\Delta_2$=$\Delta_3$) retain $C_{3z}$ symmetry~\cite{Okubo12, Leonov2015, Hayami2016, Batista_2016, Ozawa2017, takagi2018, Kurumaji2019, Motome2021} and are not nematic, whereas collinear 1\textbf{Q} stripe order is nematic but the field--nematic coupling cancels to leading order. The distorted 3\textbf{Q} state combines both key ingredients: $Z_3$ nematicity from broken $C_{3z}$, and a noncoplanar spin texture whose in-plane moments couple to in-plane fields through bond-dependent exchange. Moreover, because the distortion in \CTS{} is relatively weak, the three nematic minima remain connected by shallow, low-energy paths, facilitating domain conversion at laboratory-scale fields.

This unique energy landscape necessarily coexists with extrinsic factors. Internal strain fields generated  during growth and mounting can perturb the otherwise degenerate three minima at $B$=0 [Fig.~\ref{Fig:theory}(d)], which naturally accounts for the deterministic, reproducible zero-field domain patterns~\cite{kirstein2026}. It also explains the incomplete training in some regions [see Fig.~\ref{Fig:MLD}(b)], where local strain-induced offsets presumably outweigh the field-induced energy gain. In addition, a tiny in-plane ferromagnetic moment of the distorted 3\textbf{Q} state, omitted in our model, may provide further channels for domain selection by $B$~\cite{choi2026}. While strain is a conjugate field to nematic order and has enabled domain control in certain hexagonal antiferromagnets~\cite{little2020,hwangbo2024}, magnetic-field control requires a domain-dependent magnetic susceptibility of the underlying spin order. However, it is potentially very powerful and versatile since magnetic fields, unlike strain, control the domains without mechanical contact to the sample. 

These characteristics position \CTS{} as a versatile material in which non-coplanar spin textures---already of considerable interest for their topological Hall responses~\cite{takagi2023, park2023, meng2025, kim2025, Xiong2025, farhang2026, luo2026, zhang2026}---generate magnetically controllable nonvolatile nematic order. More generally, our findings identify $M$-type multi-\textbf{Q} antiferromagnets as promising materials for realizing magnetically-tunable electronic and thermodynamic properties. Prospects for finding such textures are favorable despite only a handful of reports to date~\cite{haldar2021, kirstein2026, kruppe2026}: in our model, distorted 3\textbf{Q} textures survive even when easy-axis anisotropies greatly exceed biquadratic interactions, against naive expectation. Nematic 3\textbf{Q} order may therefore occur widely among the broad class of $M$-type antiferromagnets.

\textbf{Acknowledgments:} P.P. was supported by the U.S. Department of Energy (DOE), Office of Science, Basic Energy Sciences, Materials Science and Engineering Division. S.A.C. was supported by the Los Alamos LDRD Program, and the National High Magnetic Field Laboratory is supported by National Science Foundation (NSF) DMR-2128556, the State of Florida, and the U.S. DOE.  C.D.B. was supported by the U.S. DOE, Office of Science, Office of Basic Energy Sciences, under Award Number DE-SC0022311. J.-G.P. was supported by the Samsung Science \& Technology Foundation (Grant No. SSTF-BA2101-05) and the Leading Researcher Program of the National Research Foundation of Korea (Grant No. 2020R1A3B2079375 and RS-2020NR049405). The KOMQUEST Center at SNU is supported by the National Research Foundation of Korea (Grant No. RS-2026-25585727). This work includes experiments performed at the Swiss spallation neutron source SINQ, Paul Scherrer Institute, Villigen, Switzerland. This research used resources at the High Flux Isotope Reactor, a DOE Office of Science User Facility operated by the Oak Ridge National Laboratory. The beam time was allocated to WAND$^2$ on proposal number IPTS-34328.1.

\providecommand{\noopsort}[1]{}\providecommand{\singleletter}[1]{#1}%

\clearpage
\onecolumngrid
\begin{center}
{\large\textbf{Supporting Information for}}\\[4pt]
{\large\textbf{Persistent field tunability of three-state nematicity driven by triple-$\mathbf{Q}$ spin textures}}
\end{center}
\vspace{6pt}
\twocolumngrid

\renewcommand{\thepage}{S\arabic{page}}
\renewcommand{\theequation}{S\arabic{equation}}
\renewcommand{\thefigure}{S\arabic{figure}}
\setcounter{page}{1}
\setcounter{equation}{0}
\setcounter{figure}{0}


\section*{Supporting Notes}

\subsection*{Supporting Note S1. Methods}
\label{app:methods}

\subsubsection*{Sample preparation and characterizations}
Single crystals of \CTS{} with carefully controlled Co composition were synthesized as described previously~\cite{park2022, park2023, park2024}. Similar to prior studies~\cite{park2023, park2025, kirstein2026}, we used a crystal batch that exhibits \TNt{} at 26.5\,K, which is the maximum transition temperature achieved by the minimized amount of Co vacancies and hence the high crystal quality. The Co concentration of these crystals is actually slightly lower than the nominal 1/3; such crystals are known to host the triple-\textbf{Q} phase~\cite{park2024}.

\subsubsection*{Optical linear dichroism (LD) imaging}
Freshly-exfoliated bulk \CTS{} samples were mounted within the variable temperature (2-300\,K) insert of a 7\,T magneto-optical cryostat (Oxford Spectromag 4000). Details of the LD experiment are provided in the main text and in the caption of Fig.~\ref{Fig:basic} (and also in Ref.~\citenum{kirstein2026}), and are briefly summarized as follows: 650\,nm light from a superluminescent diode was mechanically chopped at 137\,Hz, linearly polarized, and then polarization modulated at 100\,kHz by a photoelastic modulator between linear and cross-linear polarizations (i.e., at angles $\phi$ and $\phi + 90^\circ$ with respect to the crystal's \textbf{b}$^*$ axis).  The light was focused on to the sample at near-normal incidence (\textbf{k}$\parallel$\textbf{c}) and the reflected light intensity was detected by an avalanche photodiode.  LD is the normalized difference of reflected intensities, $(I_\phi - I_{\phi + 90^\circ})/(I_\phi + I_{\phi + 90^\circ})$, and provides a measure of the in-plane anisotropy of the optical conductivity [e.g., $\sigma_{xx}(\omega) - \sigma_{yy}(\omega)$], which can arise from, e.g., nematic (stripe-like) antiferromagnetic domains in layered hexagonal antiferromagnets \cite{zhang2021}. Importantly, for a given nematic domain the magnitude and sign of LD varies with $\phi$ as $\mathrm{cos}[2(\phi - \theta_n)]$, where $\theta_n$ is the orientation of the nematic director. Images were obtained by raster-scanning the focused probe spot over the sample surface. For the low-temperature images of nematic domains shown in this work, an image measured in the high-temperature paramagnetic phase at 42K was subtracted, to remove any small nonmagnetic backgrounds.

\begin{figure}[b]
\includegraphics[width=1\columnwidth]{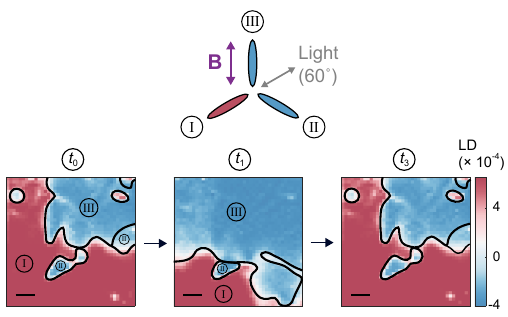} 
\caption{\label{SFig:MLD_60deg} Field training of nematic domains imaged with $\phi=60^\circ$. LD images acquired at $T = 10$\,K at time points $t_0$, $t_1$, and $t_3$ (see Fig.~\ref{Fig:MLD} in the main text), using probe light polarized at $\phi=60^\circ$ with respect to $\mathbf{Q}_{3}$ (or the magnetic field $\mathbf{B}$). A background image at 41\,K was subtracted to remove small nonmagnetic effects. These images show the non-volatile increase in type-III nematic domains after field training, that is reinitialized after subsequent thermal cycling into the paramagnetic phase.}
\end{figure}

\subsubsection*{Single-crystal neutron diffraction measurements}
We performed single-crystal neutron diffraction measurements using the WAND$^2$ diffractometer at HFIR at Oak Ridge National Laboratory [Fig.~\ref{Fig:basic}(b) of the main text]. The sample was mounted in a 6\,T vertical cryomagnet with the $(HK0)$ plane horizontal. We used an incident neutron wavelength of $\lambda = 1.486$~\AA. Also, we carried out single-crystal neutron diffraction under in-plane magnetic fields ($\mathbf{B}\parallel \mathbf{b}^*$) using the ZEBRA thermal neutron diffractometer at the Swiss spallation neutron source SINQ. The sample was mounted on an aluminum plate and loaded into a 10\,T vertical magnet (Oxford Instruments) with the horizontal scattering plane perpendicular to $\mathbf{b}^*$. We used a monochromatic neutron beam of $\lambda=1.383$~\AA{} with marginal ${\lambda}/2$ contamination using the Ge(220) reflection. The intensities of three magnetic Bragg peaks related by $C_{3z}$ rotational symmetry were measured as a function of temperature and magnetic field, following carefully controlled thermal- and field-cycling histories. We used a single $^3$He-tube detector, with appropriately adjusted slits placed in front. The positions of all magnetic Bragg peaks measured at WAND$^2$ and ZEBRA are shown in Fig.~\ref{SFig:BZ}.

\begin{figure}[t]
\includegraphics[width=0.8\columnwidth]{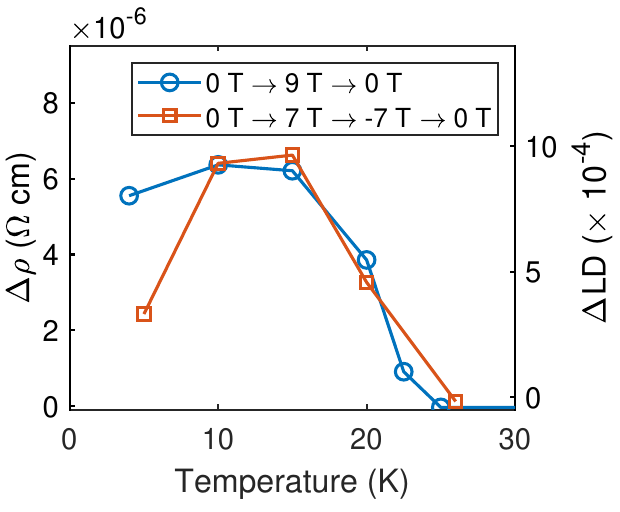} 
\caption{\label{SFig:training_Tdep} Magnitude of the changes in resistivity (blue) and LD (orange) induced by magnetic field-training at different temperatures.  The corresponding raw data are shown in Fig.~\ref{Fig:resistivity}(a) and Fig.~\ref{Fig:MLD}(d). Field-induced training of nematic domains occurs only at low temperatures in the distorted triple-\textbf{Q} AFM phase, and does not occur in the collinear single-\textbf{Q} phase above \TNt{}. The small value of $\Delta\mathrm{LD}$ at 5\,K likely arises from incomplete training due to the limited field strength of 7\,T in the LD experiments.}
\end{figure}

\begin{figure}[t]
\includegraphics[width=0.8\columnwidth]{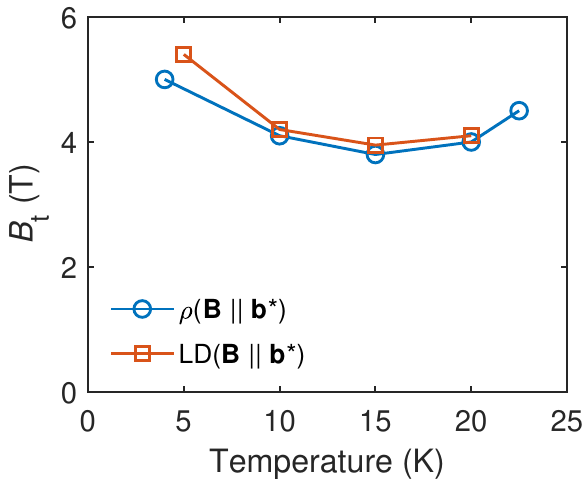} 
\caption{\label{SFig:Tfield_Tdep} Temperature dependence of the characteristic magnetic field required to activate field training ($B_{\mathrm{t}}$). Blue circles and orange squares are extracted from the first derivative of the $\rho (B)$ and LD($B$) data, respectively.}
\end{figure}

\begin{figure}[t]
\includegraphics[width=.8\columnwidth]{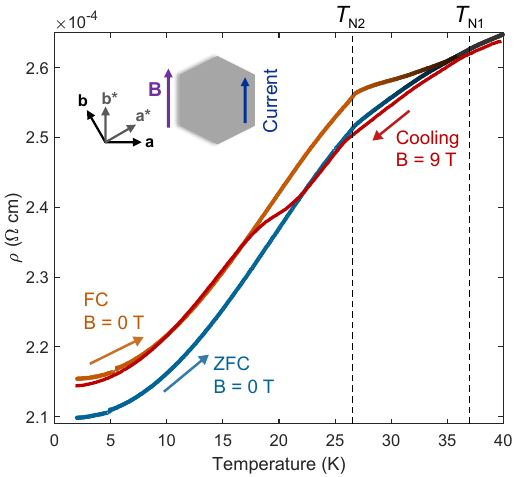} 
\caption{\label{SFig:rho_cooling} Effect of cooling in an applied in-plane magnetic field. Blue and orange curves show the temperature dependence of $\rho$ on warming from 2\,K to 100\,K at $B$=0, measured after zero-field cooling (ZFC) and after 9\,T field cooling (FC), respectively [same data as shown in Fig.~\ref{Fig:resistivity}(e) of the main text]. The red curve shows $\rho(T)$ on cooling from 40\,K to 2\,K under 9\,T (i.e., the FC protocol). The red curve transitions from the ZFC (blue) to the FC (orange) state (i.e., the nematic domains become trained) at $\sim$22\,K, which is below \TNt{}.}
\end{figure}
\begin{figure}[t]
\includegraphics[width=.8\columnwidth]{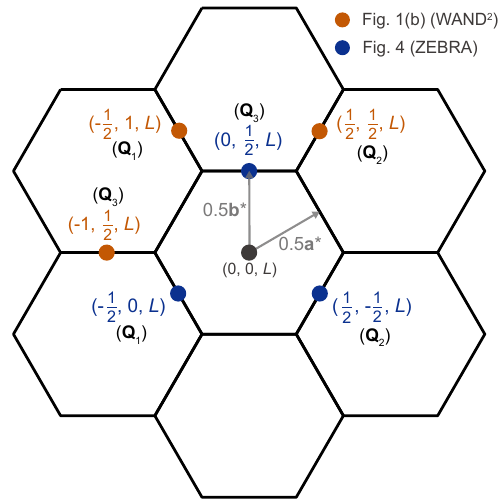} 
\caption{\label{SFig:BZ} Magnetic Bragg peaks measured in this study, overlaid on the hexagonal Brillouin zones.}
\end{figure}
\subsection*{Supporting Note S2. Consistency with previous field-dependent neutron diffraction data}
\label{app:consistency}
In Ref.~\citenum{park2023}, some of the present authors reported measurements similar to Fig.~\ref{Fig:neutron}(a) of the main text, where the intensities of the three $C_{3z}$-related magnetic Bragg peaks remained essentially unchanged under an in-plane magnetic field at 4\,K [Fig.~4e of Ref.~\citenum{park2023}]. Our retrospective examination of the precise temperature and field logs resolves this apparent contradiction between Ref.~\citenum{park2023} and Fig.~\ref{Fig:neutron}(a). As the field- and thermal-history dependence of the domain configuration was not recognized then, the three field scans of Ref.~\citenum{park2023} were conducted in series, without a thermal cycle through the paramagnetic phase separating each field scan, and also were preceded by a test field scan. According to the field-training protocol established in this work, Ref.~\citenum{park2023} therefore probed the field-dependence of an already field-trained state, corresponding to a start from $t_{1}$ rather than $t_{0}$ in the notation of Fig.~\ref{Fig:MLD}(a). In such cases, no further field-induced training occurs [see Fig.~\ref{Fig:resistivity}(d)]. Hence, with this difference taken into account, the two datasets are in fact fully consistent based on the field-training protocol established here. We also note that the conclusion of Ref.~\citenum{park2023} --- namely, that triple-\textbf{Q} AFM ordering is robust against in-plane fields up to 10\,T --- remains valid as it is still the domain populations, not the ordering itself, that are tunable by the field.

\subsection*{Supporting Note S3. Bond-nematic order parameter and field coupling}
\label{app:bond_nematic}

Here we derive the field--nematic coupling used in Eq.~\eqref{eq:field_nematic_coupling} of the main text. We use the Fourier convention of Eq.~\eqref{eq:manifold}, for which $\Delta_\nu^2=|\tilde{\mathbf S}_{\mathbf Q_\nu}|^2$ and $\sum_\nu\Delta_\nu^2=S^2$, and the lattice convention of Fig.~\ref{Fig:basic}(a), with $\mathbf Q_1 = \mathbf a^{*}/2$, $\mathbf Q_2 = (-\mathbf a^{*}+\mathbf b^{*})/2$, and $\mathbf Q_3 = -\mathbf b^{*}/2$, so that $\mathbf Q_1+\mathbf Q_2+\mathbf Q_3 = 0$.

First, the bond-dependent exchange $\mathcal{H}_{\pm\pm}$ is essential for any field--nematic coupling. In its absence, the Hamiltonian of Eq.~\eqref{eq:spin_hamiltonian} is invariant under global spin rotations about the $z$ axis, so the direction of an in-plane field can be absorbed into such a rotation and the optimized energy is independent of the field angle $\theta$ for every state on the continuous multi-\textbf{Q} manifold of $M$-type magnetic orderings. By locking the in-plane spin components to the crystal bonds, $J_{\pm\pm}$ makes the field direction a physical variable and thereby allows the in-plane field to act as a conjugate field to the bond-nematic order parameter defined below.

We define the nearest-neighbor bond correlations
\begin{equation}
\mathcal C_{\boldsymbol{\delta}}
=
\frac{1}{N_s}\sum_{\mathbf r}
\mathbf S_{\mathbf r}\cdot
\mathbf S_{\mathbf r+\boldsymbol{\delta}}
\label{eq:bond_correlations_definition}
\end{equation}

where
$\boldsymbol{\delta}=\mathbf a,\mathbf b,\mathbf a+\mathbf b$. 
For the $M$-point modulations, these correlations are
\begin{align}
\mathcal C_{\mathbf a}
&=-\Delta_1^2-\Delta_2^2+\Delta_3^2,
\nonumber\\
\mathcal C_{\mathbf b}
&=\phantom{-}\Delta_1^2-\Delta_2^2-\Delta_3^2,
\nonumber\\
\mathcal C_{\mathbf a+\mathbf b}
&=-\Delta_1^2+\Delta_2^2-\Delta_3^2
\label{eq:bond_correlations_amplitudes}
\end{align}

The two components of the bond-nematic order parameter are obtained by the rank-two projection
\begin{align}
\mathcal N_x
&=
\mathcal C_{\mathbf a}
-\frac{1}{2}
\left(\mathcal C_{\mathbf b}
+\mathcal C_{\mathbf a+\mathbf b}\right)
=
2\Delta_3^2-\Delta_1^2-\Delta_2^2,
\nonumber\\
\mathcal N_y
&=
\frac{\sqrt{3}}{2}
\left(\mathcal C_{\mathbf a+\mathbf b}
-\mathcal C_{\mathbf b}\right)
=
\sqrt{3}\left(\Delta_2^2-\Delta_1^2\right)
\label{eq:bond_nematic_amplitudes}
\end{align}

The symmetric triple-$\mathbf Q$ state has $\mathcal N_x=\mathcal N_y=0$, whereas any unequal-amplitude state has finite bond nematicity.

For a distorted triple-$\mathbf Q$ domain, let $\Delta_\nu=\Delta_{>}$ denote the dominant amplitude and let the other two amplitudes equal $\Delta_{<}$. We characterize the distortion by
\begin{equation}
r\equiv\frac{\Delta_{<}^{2}}{\Delta_{>}^{2}},
\qquad 0\leq r\leq1
\label{eq:distortion_ratio}
\end{equation}

The limits $r=0$ and $r=1$ correspond to the single-$\mathbf Q$ and three-fold symmetric triple-$\mathbf Q$ states, respectively.

The nematic vector of domain $\nu$ can then be written as
\begin{align}
\boldsymbol{\mathcal N}^{(\nu)}
&=
\mathcal N_0(r)
\left(\cos2\theta_\nu,\sin2\theta_\nu\right),
\nonumber\\
\mathcal N_0(r)
&=
2\left(\Delta_{>}^{2}-\Delta_{<}^{2}\right)
=
2S^2\frac{1-r}{1+2r}
\label{eq:nematic_domains}
\end{align}

where we used
$\Delta_{>}^{2}+2\Delta_{<}^{2}=S^{2}$, and
\begin{equation}
(\theta_1,\theta_2,\theta_3)
=
\left(\frac{2\pi}{3},\frac{4\pi}{3},0\right)
\label{eq:nematic_domain_angles}
\end{equation}

These director angles are defined modulo $\pi$. An in-plane field $\mathbf B=B(\cos\theta,\sin\theta,0)$ defines the rank-two field direction
\begin{equation}
\mathbf e_B(\theta)
=
\left(\cos2\theta,\sin2\theta\right)
\label{eq:field_director}
\end{equation}

We define the domain-dependent splitting relative to the domain-averaged energy as
\begin{equation}
\delta E_\nu^{\mathrm{3Q}}
\equiv
E_\nu^{\mathrm{3Q}}
-\frac{1}{3}\sum_{\mu=1}^{3}E_\mu^{\mathrm{3Q}}
\label{eq:domain_averaged_splitting}
\end{equation}

The leading symmetry-allowed field--nematic coupling is then
\begin{equation}
\delta E_\nu^{\mathrm{3Q}}
=
-\lambda(r)B^2
\boldsymbol{\mathcal N}^{(\nu)}\cdot
\mathbf e_B(\theta)
+
\mathcal O(B^4)
\label{eq:nematic_invariant}
\end{equation}

where $\lambda(r)$ depends on the distortion and the microscopic interactions. Because $\sum_\nu\boldsymbol{\mathcal N}^{(\nu)}=0$, the quadratic term automatically has zero domain average. Defining $C(r)\equiv-\lambda(r)\mathcal N_0(r)$ and using Eq.~\eqref{eq:nematic_domains} gives
\begin{equation}
\delta E_\nu^{\mathrm{3Q}}
=
C(r)B^2\cos[2(\theta-\theta_\nu)]
+
\mathcal O(B^4)
\label{eq:appendix_field_splitting}
\end{equation}

Numerical minimization gives $C(r)>0$ for the fitted parameters of \CTS{}. Consequently, $\mathbf B\parallel \mathbf{b^*}$, corresponding to $\theta=\pi/2$, favors domain III.

The microscopic cancellation in the single-$\mathbf Q$ limit implies $\lambda(0)=0$. Assuming analyticity, its generic leading behavior near $r=0$ is
\begin{equation}
\lambda(r)
=
\lambda_1r+\mathcal O(r^2),
\qquad
\lambda_1\propto J_{\pm\pm}
\label{eq:lambda_small_r}
\end{equation}

at leading order in the bond-dependent exchange. Consequently, $C(r)$ vanishes in the single-$\mathbf Q$ limit because $\lambda(r)\rightarrow0$, despite the finite nematic magnitude. It also vanishes in the symmetric triple-$\mathbf Q$ limit, $r\rightarrow1$, because $\mathcal N_0(r)\rightarrow0$. The leading quadratic field--nematic coupling therefore vanishes in both limiting states and is generically finite in the intermediate distorted triple-$\mathbf Q$ regime.

\subsection*{Supporting Note S4. Selection and stability of the distorted triple-$\mathbf{Q}$ state}
\label{app:stability}
Within the manifold of Eq.~\eqref{eq:manifold} of the main text, the bilinear Heisenberg energy is independent of the distribution of amplitudes among the three symmetry-related $M$-point modulations. The degeneracy is instead lifted by the competition between four-spin interactions, which favor a particular distribution of the three amplitudes, and the easy-axis single-ion anisotropy. We first formulate this competition without assuming a specific microscopic realization of the four-spin interaction and then connect the resulting coupling to the biquadratic model of Eq.~\eqref{eq:spin_hamiltonian}.
 
We introduce the normalized mode weights
\begin{equation}
x_\nu \equiv \frac{\Delta_\nu^{2}}{S^{2}},
\qquad
x_\nu \geq 0,
\qquad
x_1 + x_2 + x_3 = 1
\label{eq:mode_weights}
\end{equation}

See Eq.~\eqref{eq:manifold} of the main text for the definition of $\Delta_{\nu}$. Because the three Fourier components in Eq.~\eqref{eq:manifold} are mutually orthogonal, a general $C_{3}$-symmetric and spin-rotation-invariant four-spin interaction written in momentum space, when projected onto the three $M$-point modulations, reduces up to a constant to a single quartic invariant (see Supplementary Note in Ref.~\citenum{kirstein2026}):
\begin{equation}
\frac{E^{(4)}}{N_s S^{2}}
=
2K_{3Q}\sum_{\nu=1}^{3}x_\nu^{2}
+\mathrm{const}
\label{eq:projected_quartic}
\end{equation}

This reduction holds for any microscopic four-spin process, irrespective of whether it originates from explicit biquadratic exchange, cyclic exchange, magneto-elastic coupling, or higher-order virtual charge and orbital processes. Thus, $K_{3Q}$ is the single coefficient obtained by projecting all four-spin interactions onto the three $M$-point modulations, i.e., $K_{3Q} = K_{3Q}^{\mathrm{bq}} + K_{3Q}^{\mathrm{cyc}} + K_{3Q}^{\mathrm{me}} + \cdots$.

A positive $K_{3Q}$ penalizes concentrating the amplitude in a single Fourier mode and therefore favors the equal-amplitude (symmetric triple-$\mathbf{Q}$) state. For any four-spin interaction $\mathcal{H}_X^{(4)}$, its contribution can be defined operationally by comparing its energies in the single-$\mathbf{Q}$ and symmetric triple-$\mathbf{Q}$ states,
\begin{equation}
K_{3Q}^{X}
=
\frac{3}{4N_s S^{2}}
\left(E_{\mathrm{1Q}}^{X}-E_{\mathrm{3Q}}^{X}\right)
\label{eq:K3Q_operational}
\end{equation}

so that $K_{3Q}^{X}>0$ means that the corresponding interaction favors triple-$\mathbf{Q}$ order.
 
Meanwhile, for fixed amplitudes, the easy-axis anisotropy $A\sum_i (S_i^z)^2$ with $A<0$ is minimized by aligning $\hat{\mathbf z}$ with the mode of largest amplitude. Without loss of generality we consider the domain with $x_1 = \max(x_\nu)$ and choose $\hat{\mathbf e}_1 = \hat{\mathbf z}$, for which the anisotropy energy is $E_A/(N_s S^{2}) = A x_1$. The total energy on the manifold then becomes
\begin{equation}
\frac{E}{N_s S^{2}}
=
2K_{3Q}\sum_{\nu=1}^{3}x_\nu^{2}
+
A x_1
+\mathrm{const}
\label{eq:general_nematic_energy}
\end{equation}

Although the first term is quadratic in $x_\nu$, it is quartic in the original amplitudes $\Delta_\nu$, whereas the anisotropy term remains quadratic. Since modes 2 and 3 are symmetry equivalent within this domain, the minimum satisfies $x_2 = x_3 = (1-x_1)/2$, and the stationary condition $2K_{3Q}(3x_1-1)+A=0$ gives
\begin{equation}
x_1 = \frac{1}{3}-\frac{A}{6K_{3Q}},
\qquad
x_2 = x_3 = \frac{1}{3}+\frac{A}{12K_{3Q}}
\label{eq:general_amplitudes}
\end{equation}

At $A=0$, the minimum is the equal-amplitude (i.e., three-fold symmetric) triple-$\mathbf{Q}$ state. For $A<0$, and hence $x_1 > x_2 = x_3$, the three-fold symmetric state is continuously distorted into a nematic triple-$\mathbf{Q}$ state while remaining non-coplanar. This triple-$\mathbf{Q}$ solution exists as long as $x_2 = x_3 > 0$, which fails at $A_c = -4K_{3Q}$. The distorted triple-$\mathbf{Q}$ state is therefore stable for
\begin{equation}
|A| < 4K_{3Q}
\label{eq:general_3Q_condition}
\end{equation}

whereas for $|A| \geq 4K_{3Q}$ the minimum lies on the collinear single-$\mathbf{Q}$ boundary ($x_1 = 1$). The energy gain of the distorted state over the single-$\mathbf{Q}$ state,
\begin{equation}
\frac{E_{\mathrm{1Q}}-E_{\mathrm{3Q}}}{N_s S^{2}}
=
\frac{(4K_{3Q}+A)^{2}}{12K_{3Q}}
\label{eq:energy_gain}
\end{equation}
vanishes continuously at the boundary.
 
For the nearest-neighbor biquadratic interaction of Eq.~\eqref{eq:spin_hamiltonian}, the bond correlations of Eq.~\eqref{eq:bond_correlations_amplitudes} are uniform over all bonds of a given direction, so that
\begin{equation}
\frac{E_{\mathrm{bq}}}{N_s}
=
K_{\mathrm{bq}}
\left(
\mathcal{C}_{\mathbf a}^{2}
+\mathcal{C}_{\mathbf b}^{2}
+\mathcal{C}_{\mathbf a+\mathbf b}^{2}
\right)
=
K_{\mathrm{bq}}
\left(
4\sum_{\nu=1}^{3}\Delta_\nu^{4}
-S^{4}
\right)
\label{eq:projected_biquadratic_energy}
\end{equation}

Comparison with Eq.~\eqref{eq:projected_quartic} identifies
\begin{equation}
K_{3Q}^{\mathrm{bq}} = 2S^{2}K_{\mathrm{bq}}
\label{eq:K3Q_biquadratic}
\end{equation}
so that Eq.~\eqref{eq:general_amplitudes} becomes

\begin{equation}
x_1 = \frac{1}{3}-\frac{A}{12S^{2}K_{\mathrm{bq}}},
\qquad
x_2 = x_3 = \frac{1}{3}+\frac{A}{24S^{2}K_{\mathrm{bq}}}
\label{eq:biquadratic_amplitudes}
\end{equation}

and the critical anisotropy is
\begin{equation}
|A_c| = 8S^{2}K_{\mathrm{bq}}
\label{eq:biquadratic_critical_anisotropy}
\end{equation}

Equation~\eqref{eq:biquadratic_amplitudes} also fixes the distortion parameter of Supporting Note S3 in closed form, $r = x_2/x_1 = (8S^{2}K_{\mathrm{bq}}+A)/(8S^{2}K_{\mathrm{bq}}-2A)$, which decreases monotonically from $r=1$ at $A=0$ to $r=0$ at $A=A_c$. More generally, the stability of the nematic triple-$\mathbf{Q}$ state is controlled by the total projected coupling $K_{3Q}$, and the model-independent condition remains Eq.~\eqref{eq:general_3Q_condition}.

For \CTS, the spins are treated as classical vectors of length $S = 3/2$, for which Eq.~\eqref{eq:biquadratic_critical_anisotropy} gives $|A_c| = 18K_{\mathrm{bq}}$; all values of $|A|/K_{\mathrm{bq}}$ quoted in the main text refer to the choice of $S=3/2$.

\subsection*{Supporting Note S5. Low-energy conversion paths on the $S^{2}$ manifold}
\label{app:paths}

The gradual evolution of the nematic domains observed experimentally indicates that neighboring nematic states can be connected through continuous deformations of the local order parameter. This remains true whether the macroscopic conversion occurs coherently or through the motion of domain walls. Let
$\mathbf n=(\Delta_1,\Delta_2,\Delta_3)/S\in S^{2}$ denote the normalized order parameter and $E(\mathbf n)$ the energy landscape shown in Fig.~\ref{Fig:theory}(a) of the main text. For overdamped relaxational dynamics, the probability of a trajectory $\mathbf n(t)$ is governed, in the weak-noise limit, by the Onsager--Machlup/Freidlin--Wentzell action~\cite{OnsagerMachlup1953, Freidlin1998},
\begin{equation}
\mathcal{S}[\mathbf n]
=
\frac{1}{4D}
\int dt\,
\left|
\dot{\mathbf n}
+
\mu\,\nabla_{S^{2}}E(\mathbf n)
\right|^{2}
\label{eq:FW_action}
\end{equation}
where $\nabla_{S^{2}}$ is the gradient projected onto the tangent plane of the sphere, $\mu$ is a mobility, and $D$ is the noise strength. The most probable transition proceeds along a path that reaches the lowest available saddle point of the energy landscape. For the gradient dynamics assumed in Eq.~\eqref{eq:FW_action}, the dominant activation cost is therefore determined by the energy barrier separating the initial minimum from this saddle point.

The angular separation
\begin{equation}
d_{ij}=\arccos\left(\mathbf n_i\cdot\mathbf n_j\right)
\label{eq:geodesic_distance}
\end{equation}
provides a convenient measure of the local order-parameter deformation connecting two minima $\mathbf n_i$ and $\mathbf n_j$. It is also used as the path coordinate in Fig.~\ref{Fig:theory}(d). When the easy-axis anisotropy is weak, the three distorted triple-$\mathbf Q$ minima remain close to the symmetric point
$\Delta_1=\Delta_2=\Delta_3$ and are separated by shallow energy barriers. Field-induced conversion can therefore occur through relatively small and energetically inexpensive changes of the three modulation amplitudes. This provides a simple qualitative explanation for why the weakly distorted triple-$\mathbf Q$ state supports the smooth and readily accessible domain conversion observed experimentally.

\end{document}